\documentclass[12pt]{article}

\usepackage{newtxtext,newtxmath}
\usepackage{graphicx}
\usepackage[letterpaper,margin=1in]{geometry}
\usepackage{comment}
\usepackage{xr}
\usepackage[normalem]{ulem}
\usepackage{booktabs}
\usepackage{multirow}
\renewenvironment{abstract}{\quotation}{\endquotation}  

\usepackage[numbers,sort&compress]{natbib}

\usepackage{makecell}

\makeatletter
\renewcommand{\fnum@figure}{\textbf{Figure \thefigure}}
\renewcommand{\fnum@table}{\textbf{Table \thetable}}
\makeatother

\usepackage{hyperref}
\usepackage{url}

\def\scititle{Electrostatically Stabilized Cavity-Induced Ferroelectricity}
\title{\boldmath \scititle}

\author{
\protect\parbox{1\textwidth}{
\centering
Abhishek Halder$^{1}$, Mohit Tanwani$^{2}$, Kartick Biswas$^{3}$, Sadanand Powar$^{2}$, Kowsika Nagesh$^{1}$, Arunabha Mondal$^{1}$, Andrey Baydin$^{4,5}$, 
Mattia Udina$^{6,7}$,
Indranil Paul$^{7}$, Pavan Nukala$^{3}$, David Hagenm\"uller$^{6}$\thanks{Corresponding author. Email: david.hagenmuller@ipcms.unistra.fr}\hspace{0.4em}, Sujit Das$^{2}$\thanks{Corresponding author. Email: sujitdas@iisc.ac.in}\hspace{0.4em}, 
Manukumara Manjappa$^{1}$\thanks{Corresponding author. Email: mmanjappa@iisc.ac.in}
\protect\\[0.7em]
{\small
$^{1}$ Department of Instrumentation and Applied Physics, Indian Institute of Science, C. V. Raman Road, Bengaluru 560012, Karnataka, India. \protect\\
$^{2}$ Materials Research Centre, Indian Institute of Science, C. V. Raman Road, Bengaluru 560012, Karnataka, India. \protect\\
$^{3}$ Centre For Nano Science and Engineering, Indian Institute of Science, C. V. Raman Road, Bengaluru 560012, Karnataka, India. \protect\\
$^{4}$ Department of Electrical and Computer Engineering,
Rice University, Houston, TX, USA. \protect\\
$^{5}$ Smalley--Curl Institute,
Rice University, Houston, TX, USA. \protect\\
$^{6}$ Institut de Physique et Chimie des Mat\'eriaux
de Strasbourg (UMR 7504),
Universit\'e de Strasbourg and CNRS,
67200 Strasbourg, France. \protect\\
$^{7}$ Laboratoire Mat\'eriaux et Ph\'enom\`enes Quantiques,
Universit\'e Paris Cit\'e, CNRS,
75205 Paris, France. \protect\\
}
}
}

\date{}

\begin{document} 

\maketitle

\begin{abstract} 
Electromagnetic resonances control collective states of matter, yet their role in ferroelectricity remains unclear. We demonstrate room-temperature polarization switching in quantum-paraelectric SrTiO$_3$ thin films ultrastrongly coupled to terahertz split-ring metamaterial cavities. Piezoresponse force microscopy reveals persistent, electrically switchable domains in resonant and quasi-resonant structures, and no persistent switching in bare films or nonresonant structures. Raman spectroscopy and Kelvin probe force microscopy reveal pronounced local polar distortions exclusively within the cavities. Transmission electron microscopy reveals aligned in-plane ionic displacements even in truncated structures lacking a cavity resonance. Our model shows that metallic screening can stabilize polar order, whereas cavity vacuum fluctuations alone cannot explain the observed distortions. These findings distinguish polar-order stabilization from resonance-dependent electrical switchability, establishing cavity environments as control parameters for ferroelectricity.
\end{abstract}

\noindent

Engineering the electromagnetic environment through cavity coupling is emerging as a promising route to tailoring material properties \cite{Science-2021} and controlling quantum phases~\cite{Nat-Mat-2017,APR-2022,Bloch2022}. Advances in resonator design and material integration enable strong hybridization between confined electromagnetic vacuum fields and collective excitations in solids~\cite{Sheinfux2024,Kipp2025}, opening opportunities to reshape their physical properties without external driving. Experimental studies have reported cavity-associated modifications of superconductivity~\cite{Anoop-2025,Basov-Nat-2026,Hongjing-Arxiv2026,NbSe2_Cavity_SC-Nat-2026,Weibo-SC-Arxiv2026,Fausti-SC-Arxiv2026}, metal--insulator transitions~\cite{Jarc-2023}, quantum Hall phases~\cite{Appugl-2022,Enkner-2025,Graziotto2026}, ferromagnetism~\cite{Anoop-2021}, and charge transport~\cite{Orgiu2015,Kumar-2024}.

SrTiO$_3$ is a prototypical quantum paraelectric whose transverse optical phonon mode softens upon cooling, while quantum fluctuations prevent the development of long-range ferroelectric order~\cite{PhysRevB-1979,PhysRevB-2000}. Recent experiments have revealed mesoscopic polar correlations~\cite{Fauque2022} and polarization density waves~\cite{Orenstein2025}. Its proximity to a ferroelectric instability makes it highly sensitive to external perturbations. In bulk crystals, ferroelectricity can be induced by intense terahertz~\cite{THz-STO_Sci-2019} and optical excitations~\cite{Opt-STO-Sci-2019}, chemical substitution~\cite{PhysRevLett-1999,PhysRevLett-2006,Rischau2017}, and surface modifications~\cite{PhysRevMaterials-2019}. In thin films~\cite{RevModPhys2005}, epitaxial strain~\cite{Haeni2004} and defects~\cite{Jang2010,Wang2026} can modify the soft-mode dynamics and promote polar distortions. Local inversion-symmetry breaking also gives rise to first-order Raman activity at room temperature~\cite{Rabuffetti2008,Du2004}, even in the absence of established long-range ferroelectric order. Theoretical studies have predicted that coupling to cavity vacuum fluctuations can stabilize ferroelectric order in SrTiO$_3$ by reducing lattice quantum fluctuations, both in multimode plasmonic cavities~\cite{Ashida2020} and in single-mode Fabry--Perot cavities~\cite{Latini2021}. Conversely, a spatially resolved treatment of the electromagnetic continuum predicts that metallic cavity boundaries can suppress ferroelectric correlations in quantum paraelectric materials~\cite{PhysRevResearch-2023}.

\begin{figure}
\centering
\includegraphics[width=1\textwidth]{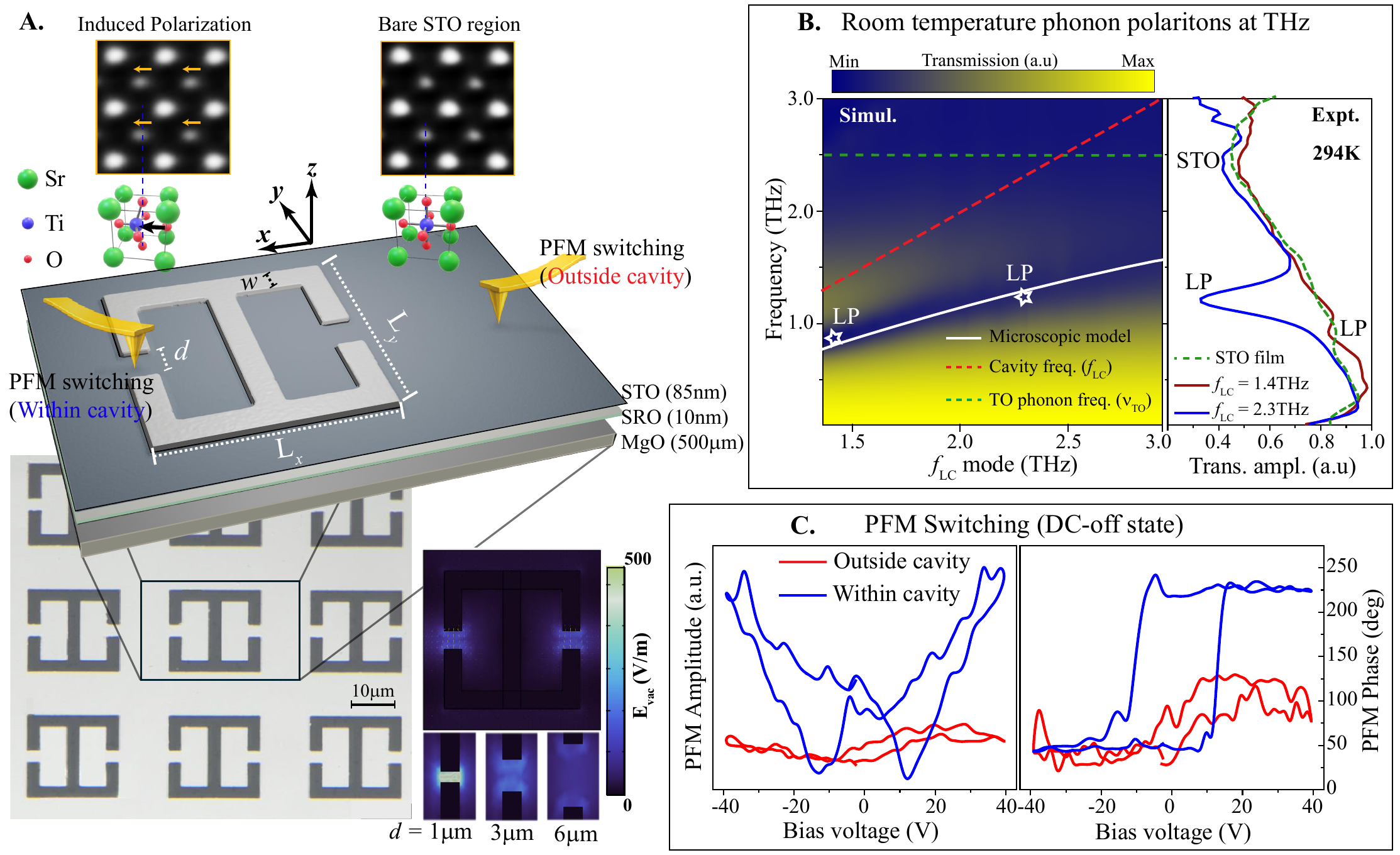} 
\caption{\textbf{Piezoresponse force microscopy (PFM) and THz characterization of cavity-integrated SrTiO$_3$ films.} (\textbf{A}) Optical image and schematic of the THz split-ring cavity, showing the unit-cell dimensions (lengths $L_x$ and $L_y$, width $w$, and capacitive gap $d$) and metal thickness (150\,nm). The inset illustrates in-plane atomic polarization within the metallic gap, supported by high-resolution TEM images of atomic displacements (arrows are guides to the eye), in contrast to symmetric bare SrTiO$_3$. Simulated in-plane vacuum electric-field distributions ($E_{\rm vac}$) for gap widths $d=1,3,6\,\upmu$m and corresponding resonance frequencies $f_{\rm LC}=1.25$, $1.4$, and $1.5$\,THz. (\textbf{B}) Simulated phonon-polariton dispersion and measured transmission spectra showing coupling between the SrTiO$_3$ soft phonon (broad peak at $2.5$\,THz) and LC modes of MM cavities with varying dimensions. The white curve is a fit to the microscopic model; stars mark measured lower-polariton (LP) transmission resonances for $f_{\rm LC}=1.4$ and $2.3$\,THz. (\textbf{C}) Contact-mode PFM switching spectroscopy amplitude and phase responses after DC bias removal, measured on bare SrTiO$_3$ and within the gap ($d=1\,\upmu$m) of a cavity tuned to the room-temperature soft-phonon resonance ($f_{\rm LC}=2.5$\,THz).}
\label{fig:ConcptFig}
\end{figure}

Despite these theoretical predictions, it remains experimentally unclear whether a cavity can stabilize ferroelectric order in SrTiO$_3$ and how its electromagnetic resonances and metallic boundaries contribute to this effect. To address these questions, we investigate SrTiO$_3$ thin films ultrastrongly coupled to terahertz (THz) split-ring metamaterial (MM) resonators~\cite{Ciuti2005,Todorov2010} (Fig.~\ref{fig:ConcptFig}), with a normalized coupling strength of $\eta=0.6$. Piezoresponse force microscopy switching spectroscopy (PFM-SS) reveals persistent, electrically switchable domains within resonant cavities but not in bare SrTiO$_3$ or nonresonant structures. While scanning Kelvin probe force microscopy (SKPFM) and Raman measurements provide complementary evidence of local polar order, transmission electron microscopy (TEM) reveals a striking feature of aligned in-plane ionic displacements in truncated metallic structures without an LC resonance. This observation raises a fundamental question: is cavity resonance essential for the emergence and stabilization of polar order? Our microscopic model shows that coupling to cavity vacuum fluctuations alone cannot account for these distortions, whereas metallic screening can stabilize local polar order. A picture thus emerges in which the metallic boundaries and the electromagnetic resonance play distinct roles in polar-order stabilization and electrical switchability, opening new avenues for controlling ferroelectricity through cavity engineering.

\section*{Results}

\subsection*{SrTiO$_3$ thin films integrated with THz metamaterial cavities}

We investigated an 85-nm-thick SrTiO$_3$ film grown epitaxially on a 10-nm SrRuO$_3$ buffer layer deposited on an MgO substrate [see Materials and Methods~\cite{Suppl-Info}]. X-ray diffraction indicates a nearly relaxed film with a residual strain of $\sim0.9\%$, consistent with strain relaxation through the surface cracks observed by atomic force microscopy (AFM). This residual strain alone is unlikely to account for room-temperature ferroelectricity~\cite{Haeni2004, RevModPhys2005, shovon-STO}. THz-time domain transmission measurements reveal a broad soft-phonon resonance near $2.5$\,THz, characteristic of quantum paraelectric SrTiO$_3$ (Fig.~\ref{fig:ConcptFig}B and ~\cite{Suppl-Info}). The SrTiO$_3$ film was integrated with planar THz split-ring MM cavities with varying capacitive gap widths $d$ (Fig.~\ref{fig:ConcptFig}A and ~\cite{Suppl-Info}). Finite-element simulations reveal an inductive-capacitive (LC) mode at frequency $f_{\textrm{LC}}$, with vacuum electric-field fluctuations confined to subwavelength volumes of approximately $2$--$150\,\upmu\mathrm{m}^3$. The nearly uniform in-plane electric field extends into the underlying SrTiO$_3$ film. The resonant structures ($f_{\rm LC} \sim 2.5$\,THz; $d=1$ and $6\,\upmu$m) exhibit quality factors of $Q\simeq10$ and $8$, respectively, with LC resonances spectrally overlapping the broad soft-phonon resonance. To characterize the coupling between the LC mode and the SrTiO$_3$ soft-phonon at $2.5$\,THz, we performed numerical simulations and THz time-domain transmission spectroscopy measurements. Fits to a microscopic model [~\cite{Suppl-Info}] reveal ultrastrong coupling at room temperature, with a normalized coupling strength $\eta=\Omega_{\rm R}/f_{\rm LC}\simeq0.6$, where $\Omega_{\rm R}$ denotes half the resonant Rabi splitting. Within the experimental bandwidth (up to $3$\,THz), transmission measurements on cavities with $f_{\rm LC}=1.4$ and $2.3$\,THz resolve the lower-polariton (LP) branch, in good agreement with both numerical simulations and the microscopic model [Fig.~\ref{fig:ConcptFig}B and ~\cite{Suppl-Info}].

\subsection*{Spatially resolved polarization switching and domain mapping}

Having established ultrastrong coupling between the LC mode and the soft phonon, we next investigated whether the cavity environment modifies the polar response of the SrTiO$_3$ film. To this end, we performed contact-resonance PFM-SS measurements, using the SrRuO$_3$ layer as the bottom ground electrode and a conductive tip to apply the DC bias (Fig.~\ref{fig:ConcptFig}A). Measurements inside the MM gaps were directly compared with those performed on nonresonant structures and the bare regions of the same SrTiO$_3$ film to distinguish the influence of the resonant structures from intrinsic material effects. Outside the cavities, the SrTiO$_3$ film exhibits no appreciable hysteresis in either the amplitude or phase response, consistent with its paraelectric state. In striking contrast, measurements within the gap ($d=1\,\upmu$m) of an MM cavity tuned to the SrTiO$_3$ soft-phonon resonance ($f_{\rm LC}=2.5$\,THz) reveal pronounced butterfly-shaped amplitude hysteresis accompanied by a $180^{\circ}$ phase reversal, characteristic of switchable ferroelectric polarization (Fig.~\ref{fig:ConcptFig}C).

\begin{figure}
\centering
\includegraphics[width=1\textwidth]{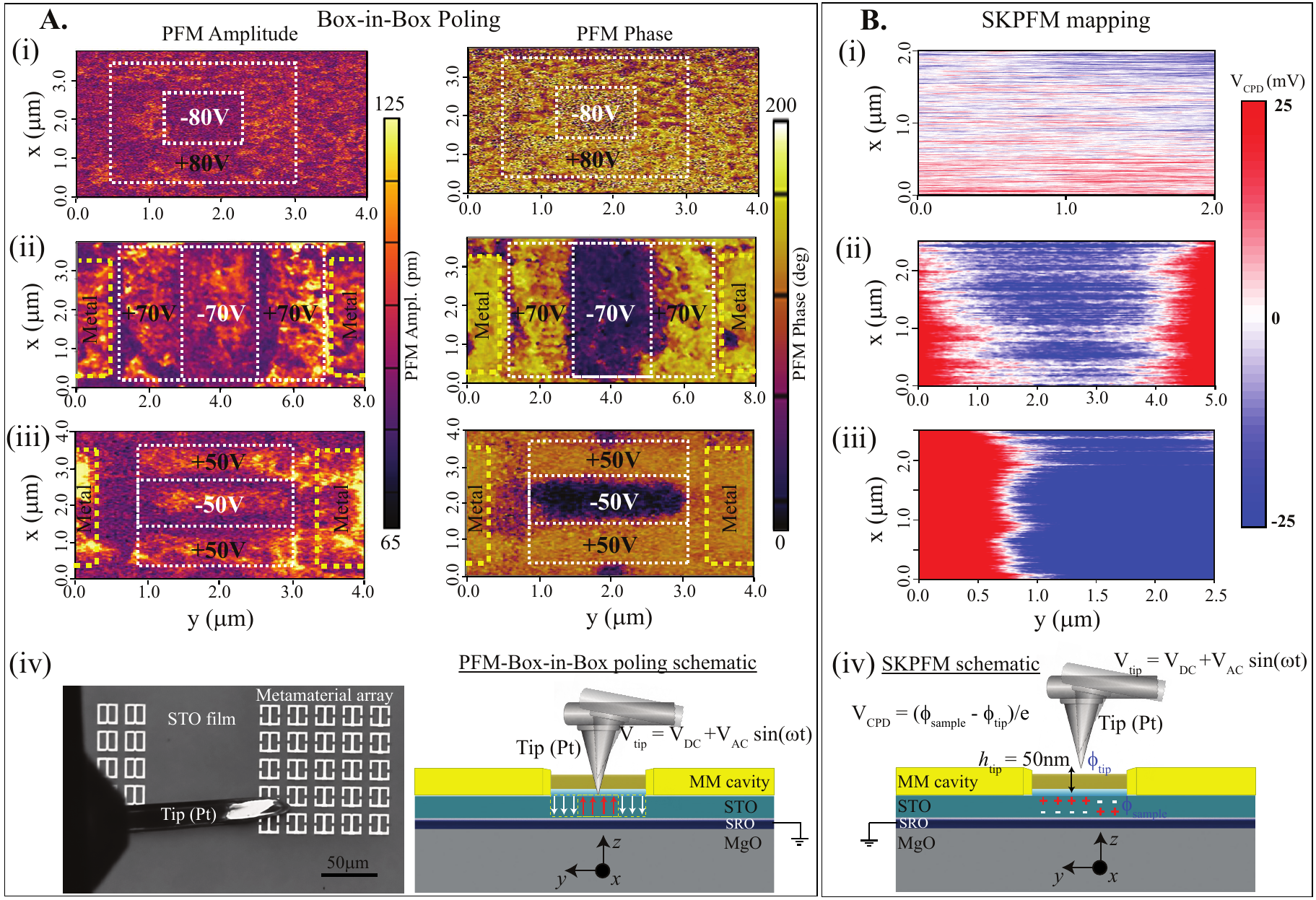} 
\caption{\textbf{Box-in-box (BIB) poling and scanning Kelvin probe force microscopy (SKPFM) measurements.} (\textbf{A}) PFM amplitude and phase images after BIB poling (i) outside the cavity and within quasi-resonant MM cavities with (ii) $d=6\,\upmu$m ($f_{\rm LC}=1.5$\,THz) and (iii) $d=3\,\upmu$m ($f_{\rm LC}=1.4$\,THz). (iv) Optical image of the sample and PFM tip, with a schematic of BIB poling within the gap. White dashed boxes delineate the DC-poled regions, with applied voltages indicated; yellow dashed lines mark the electrode boundaries. PFM measurements were performed 15\,min after DC bias removal to minimize nonferroelectric contributions to the switching contrast, particularly transient charge trapping. Spatial coordinates are defined in Fig.~\ref{fig:ConcptFig}A. (\textbf{B}) SKPFM maps of the surface contact potential difference ($V_{\rm CPD}$) measured (i) outside the cavity and within the same MM cavity geometries as in (A), with (ii) $d=6\,\upmu$m and (iii) $d=3\,\upmu$m. (iv) Schematic of the noncontact SKPFM measurement within the gap.}
\label{fig:D33BiB} 
\end{figure}

To determine how this switching response depends on the cavity geometry, we mapped the local PFM hysteresis within MM cavities with gap widths $d=1$, $3$, and $6\,\upmu$m, as well as outside the cavities (~\cite{Suppl-Info}). Maps comprising approximately 2000 pixels each provide a statistical picture of the nucleation bias $V_{\rm c}$ required to initiate polarization reversal [~\cite{Suppl-Info}]. This bias is defined as the voltage at which the PFM phase first deviates by 5.4$^{\circ}$ from its constant pre-switching value, marking the onset of polarization switching (see Materials and Methods). Despite spatial variations, $V_{\rm c}$ increases systematically with gap width, ranging from approximately $15$--$24$\,V for $d=1\,\upmu$m to $21$--$34$\,V and $29$--$38$\,V for $d=3$ and $6\,\upmu$m, respectively (~\cite{Suppl-Info}). The lower nucleation biases in narrower gaps may reflect a reduced energy barrier for polarization reversal, potentially influenced by the cavity environment and stronger electric fields.

The systematic decrease in nucleation bias with decreasing gap width raises the question of whether extended polar domains can be written at correspondingly lower voltages. We investigated this using DC box-in-box (BIB) poling (Fig.~\ref{fig:D33BiB}A). Outside the cavities, neither phase reversal nor amplitude contrast is observed, even at a bias of 80\,V. Within the MM gaps of $3$ and $6\,\upmu$m, poling at $\pm50$ and $\pm70$\,V, respectively, produces pronounced amplitude contrast and a $180^{\circ}$ phase reversal, confirming reversible polarization switching characteristic of ferroelectric behavior. For $d=1\,\upmu$m, comparable contrast is obtained at reduced poling voltage of $\pm25$\,V (~\cite{Suppl-Info}). These results reveal spatially extended, switchable polar domains within the cavity gaps, with progressively lower poling voltages as the MM gap width decreases.

To complement the electromechanical measurements and probe the electrostatic environment of the polar regions, we performed scanning Kelvin probe force microscopy (SKPFM). The resulting maps reveal a pronounced surface-potential contrast within the cavity gaps, compared with the weak and nearly uniform response of bare SrTiO$_3$ (Fig.~\ref{fig:D33BiB}B). In bare SrTiO$_3$, the incoherent soft-mode fluctuations yield no net polarization, consistent with its quantum-paraelectric character. By contrast, the spatial variations within the cavity gaps ($d$ = 6 and 3$\mu$m), including regions of opposite surface-potential contrast, are consistent with local polar order and associated bound charges, whose electrostatic fields modify the surface potential and effective work function. The dependence of the surface contact potential difference, $V_{\rm CPD}$, on the gap width may reflect different polarization strengths and configurations. Together, these measurements reveal a polar response confined only to the cavity gaps, with electrical switching becoming easier as the gap width decreases.

\begin{figure}
\centering
\includegraphics[width=1\textwidth]{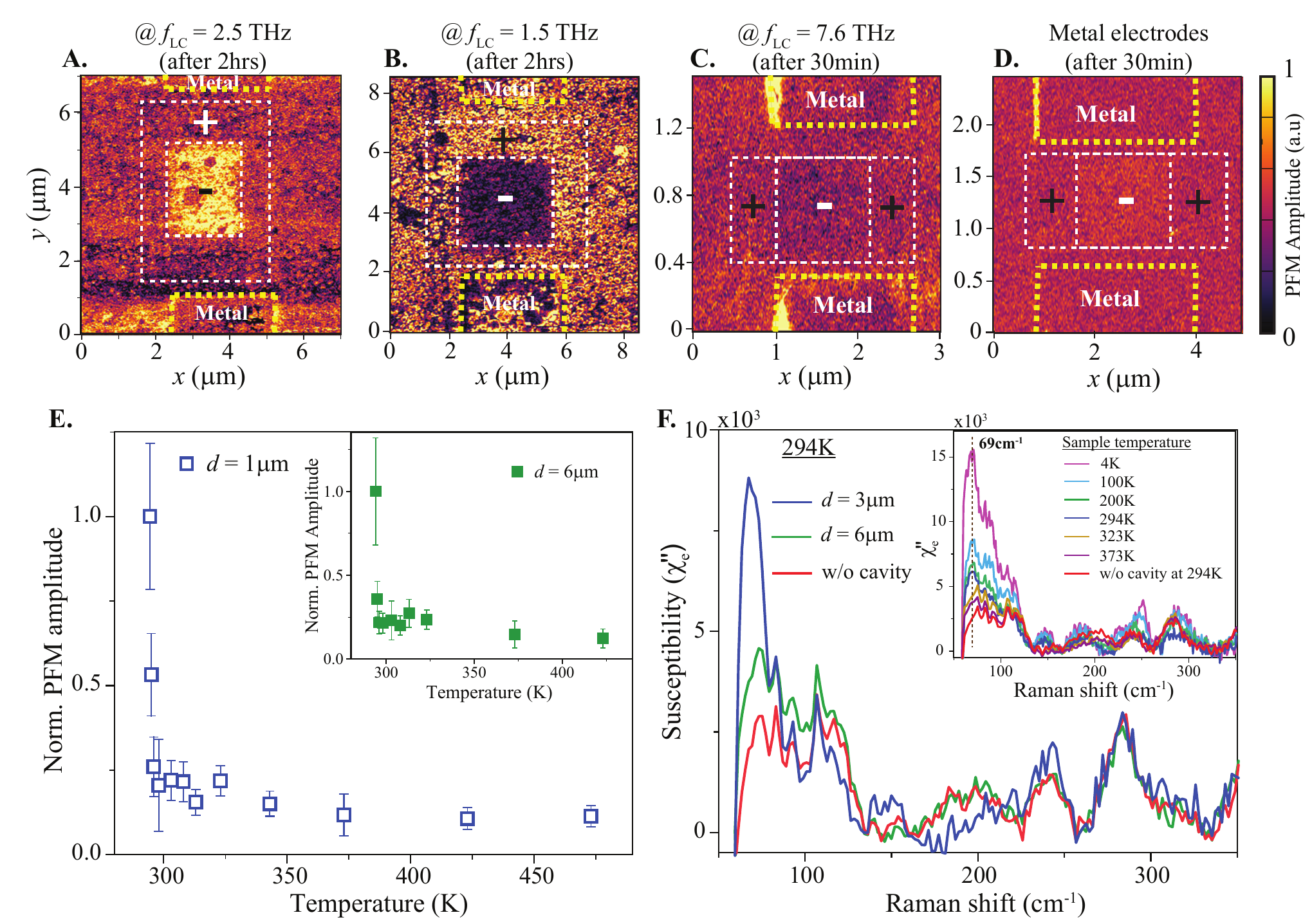} 
\caption{\textbf{Resonance-dependent switching, thermal stability, and Raman response.} Box-in-box poling measurements in (\textbf{A}) resonant ($f_{\rm LC}=2.5$\,THz) and (\textbf{B}) quasi-resonant ($f_{\rm LC}=1.5$\,THz) cavities with $d=6\,\upmu$m, recorded 2\,h after bias removal; (\textbf{C}) an off-resonant cavity ($f_{\rm LC}=7.6$\,THz) and (\textbf{D}) nonresonant metallic electrodes, both with $d=1\,\upmu$m, recorded 30\,min after removal of the $\pm70$\,V bias. (\textbf{E}) Temperature dependence of PFM amplitude under $\pm40$\,V for $d=1\,\upmu$m ($f_{\rm LC}=1.25$\,THz), normalized to its value at 294\,K, showing a pronounced decrease above 300\,K. The inset shows a similar trend for $d=6\,\upmu$m ($f_{\rm LC}=1.5$\,THz). (\textbf{F}) Room-temperature Raman susceptibility ($\chi''_{e}$) outside the cavity and within gaps of $d=3$ and $6\,\upmu$m ($f_{\rm LC}=1.4$ and $1.5$\,THz, respectively). The inset shows the temperature dependence of the Raman feature near $69$\,cm$^{-1}$ for $d=3\,\upmu$m. Above 294\,K, this feature weakens and blueshifts, with the spectrum progressively approaching that of bare SrTiO$_3$.}
\label{fig:PFM-TD}
\end{figure}

\subsection*{Resonance and temperature dependence of the polar response}

The confinement of switchable polarization to the cavity gaps raises the question of whether the electromagnetic resonance is essential for this response. To address this question, we investigated the stability of the written domains in resonant and off-resonant cavities, as well as in metallic structures lacking an LC resonance. Following BIB poling at $\pm70$\,V, the gap region of a resonant MM cavity ($f_{\textrm{LC}}=2.5$\,THz, $d=6\,\upmu$m) was imaged by PFM two hours after removal of the DC bias. The switched domains remained clearly visible (Fig.~\ref{fig:PFM-TD}A), indicating long-lived polarization states. In contrast, BIB poling outside the cavity, over a $12\,\upmu\mathrm{m}\times12\,\upmu\mathrm{m}$ region, produced no observable domain contrast 15 minutes after bias removal (~\cite{Suppl-Info}). To assess the role of cavity resonance, we performed additional BIB poling measurements on quasi-resonant ($f_{\textrm{LC}}=1.5$\,THz, $d=6\,\upmu$m) and strongly detuned ($f_{\textrm{LC}}=7.6$\,THz, $d=1\,\upmu$m) cavities, relative to the $2.5$\,THz soft phonon. The quasi-resonant cavity showed persistent but relatively weak polarization domains after 2\,h (Fig.~\ref{fig:PFM-TD}B), whereas the strongly detuned cavity showed no persistent switched domains 30\,min after removal of the DC bias (Fig.~\ref{fig:PFM-TD}C). Similarly, simple metallic electrodes separated by $1\,\upmu$m and $5\,\upmu$m gaps, but lacking an LC resonance, exhibited no persistent switched domains [Fig.~\ref{fig:PFM-TD}D and ~\cite{Suppl-Info}]. Together, these observations establish the resonance dependence of persistent polarization switching. Additional retention measurements and control experiments are presented in the supplementary materials~\cite{Suppl-Info}.

Having established the resonance dependence of persistent switching, we next examined the thermal stability of the polar response through temperature-dependent PFM measurements in quasi-resonant MM cavities ($f_{\rm LC}=1.25$\,THz, $d=1\,\upmu$m and 1.5\,THz, $d=6\,\upmu$m). The PFM amplitude decreases with increasing temperature, accompanied by the disappearance of the butterfly-shaped hysteresis (~\cite{Suppl-Info}). The normalized peak-to-peak PFM amplitude measured under $\pm40$\,V shows a sharp suppression above 300 K (Fig.~\ref{fig:PFM-TD}E), suggesting a loss of switchable polarization. This behavior may be consistent with a first-order transition, although further measurements are needed to establish its nature. No comparable temperature dependence is observed outside the cavities (~\cite{Suppl-Info}). Furthermore, BIB poling of the cavity sample at 373\,K yields neither amplitude nor phase contrast (~\cite{Suppl-Info}), consistent with the loss of switchable polarization observed in Fig.~\ref{fig:PFM-TD}E and indicative of a paraelectric state.

To investigate whether the loss of switchable polarization upon heating is accompanied by changes in the polar lattice distortions, we performed temperature-dependent Raman spectroscopy within the cavity gaps ($d=3$ and $6\,\upmu$m), using a 50$\times$ objective with a measured focal spot $\simeq 2.3\,\upmu$m. Compared with the weak, broad low-frequency response of bare SrTiO$_3$, attributed to local polar distortions associated with oxygen vacancies~\cite{Du2004,Rabuffetti2008,Jang2010}, the Raman response within the cavity gaps exhibits a pronounced enhancement near 69\,cm$^{-1}$ ($\simeq 2$\,THz; Fig.~\ref{fig:PFM-TD}F). This feature may indicate first-order Raman activity associated with local inversion-symmetry breaking. With increasing temperature, the feature weakens, broadens, and blueshifts above 294\,K, consistent with changes in the soft TO$_1$ phonon response (~\cite{Suppl-Info}. The similar temperature dependence of the Raman and PFM responses (Figs.~\ref{fig:PFM-TD}E and \ref{fig:PFM-TD}F) provides complementary evidence linking electrical switching to local polar distortions within the cavity gaps.

\subsection*{Polar distortions in truncated metallic structures}

\begin{figure} 
\centering
\includegraphics[width=1\textwidth]{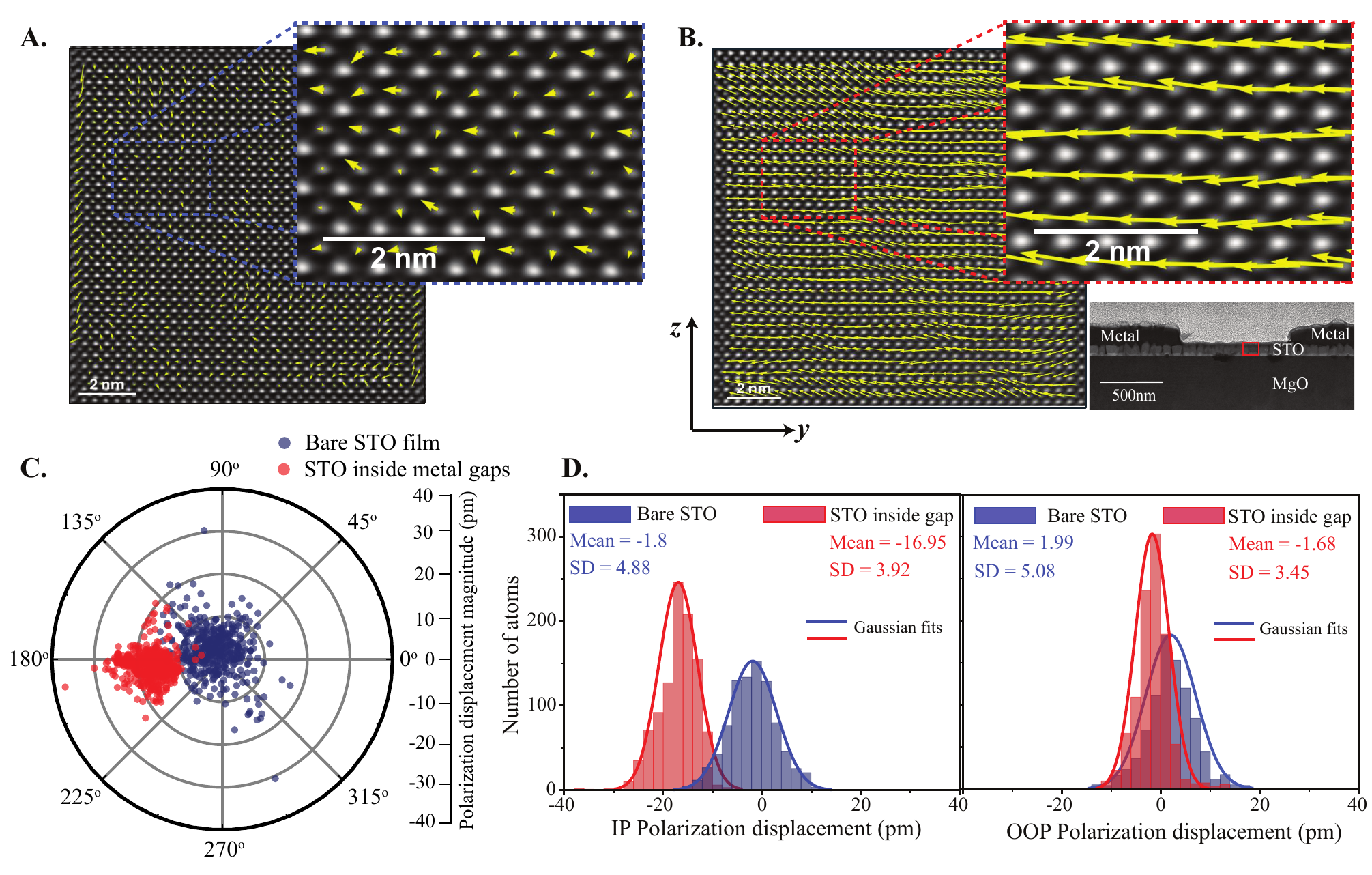} 
\caption{\textbf{Polar distortions within the metallic gap of a truncated MM structure.} High-resolution TEM maps of Ti-atom displacements (\textbf{A}) in bare SrTiO$_3$ outside the gap and (\textbf{B}) within the gap, revealing pronounced in-plane alignment. The inset shows a cross-sectional image of the gap, with the red box marking the examined region. (\textbf{C}) Polar plot of the magnitude and angular distribution of Ti-atom displacements inside and outside the gap.
(\textbf{D}) Histograms of the in-plane (IP) and out-of-plane (OOP) displacement components in both regions, with Gaussian fits.}
\label{fig:TEMFig}
\end{figure}

The above measurements establish the importance of the cavity resonance for persistent polarization switching. However, the absence of persistent switching in nonresonant metallic structures does not necessarily imply the absence of polar order. To distinguish these two effects, we examined a truncated MM structure lacking the inductive section and therefore supporting no LC resonance, similar to that used in Fig.~\ref{fig:PFM-TD}D. Using high-resolution transmission electron microscopy (HR-TEM), we imaged the local atomic displacements within the SrTiO$_3$ lattice inside and outside the metallic gap, providing microscopic insight into polar distortions associated with broken inversion symmetry. Figure~\ref{fig:TEMFig} shows the corresponding Ti-atom displacement vectors. Strikingly, while the displacements outside the gap are small and largely randomly oriented (Fig.~\ref{fig:TEMFig}A), those within the gap exhibit a pronounced in-plane (IP) alignment, revealing a spatially extended polar order (Fig.~\ref{fig:TEMFig}B). Additional TEM measurements at different locations outside and within the gap are presented in the supplementary materials (~\cite{Suppl-Info}). The statistical distributions of displacement magnitude and orientation are shown in the polar plot of Fig.~\ref{fig:TEMFig}C, while the corresponding IP and out-of-plane (OOP) components, together with Gaussian fits, are presented in Fig.~\ref{fig:TEMFig}D. Within the gap, the IP component exhibits a mean Ti displacement of $\simeq 17$\,pm (standard deviation $\simeq 3.9$\,pm), indicating a pronounced preferential alignment. By contrast, outside the gap, the mean displacement is only $\simeq 1.8$\,pm (standard deviation $\simeq 4.9$\,pm), consistent with the absence of a well-defined displacement direction. The mean OOP displacements remain close to zero in both regions ($<2$\,pm in magnitude), well within the widths of their respective distributions. We further imaged the SrTiO$_3$ beneath the metal, revealing large mean IP and OOP displacements of $\simeq15$\,pm in close proximity to the metal interface (~\cite{Suppl-Info}). Together with the PFM control measurements, these observations suggest that the conditions required to stabilize polar order differ from those required for persistent electrical switching.

\subsection*{Microscopic mechanisms of polar-state stabilization}

The observation of polar order in nonresonant metallic structures suggests that the metallic environment itself plays an important role in stabilizing the polar state. In resonant structures, however, coupling to the confined vacuum field may provide an additional contribution. We therefore examine two distinct mechanisms: the modification of polarization fluctuations through cavity coupling and the electrostatic screening of polarization charges by the metallic environment. 

We first consider the coupling of a polar soft mode to the confined vacuum field~\cite{Ashida2020,Latini2021,PhysRevResearch-2023}, focusing on a single polarization component aligned with the MM cavity field. Integrating out the cavity photons generates a spatially nonlocal interaction that modifies polarization fluctuations. Gauge invariance requires this interaction to vanish at zero frequency, leaving the static harmonic free energy unchanged~\cite{Suppl-Info}. Nevertheless, cavity coupling suppresses polarization fluctuations, reducing the quadratic coefficient of the effective free energy governing the stability of the paraelectric state and locally favoring polar order, consistent with previous predictions~\cite{Ashida2020,Latini2021}. However, this effect is far too weak to account for the observed polar distortions. The cavity-induced reduction in stiffness corresponds to a local softening of the polar mode,
\begin{equation}
\delta\Omega_{\mathrm{cav}}^2 \sim -\frac{u l_0^2}{MN}f(T),
\label{cavity_corr}
\end{equation}
where $u$ is the quartic anharmonic coefficient, $M$ the effective polar-mode mass, $N$ the number of SrTiO$_3$ unit cells coupled to the LC cavity mode, and $l_0=\sqrt{\hbar/(M\Omega_0)}$ the characteristic displacement scale associated with the soft-mode frequency $\Omega_0/(2\pi)\simeq2.5$\,THz. The positive dimensionless function $f(T)$ accounts for the redistribution of polarization fluctuations among polariton modes and their thermal populations, vanishing in the classical high-temperature limit. Neglecting the energy cost of spatial polarization variations, a cavity-induced ferroelectric instability requires the softening to overcome the intrinsic stiffness, $|\delta\Omega_{\mathrm{cav}}^2|>\Omega_0^2$. For our experimental parameters~\cite{Suppl-Info}, however, we obtain $|\delta\Omega_{\mathrm{cav}}^2|/\Omega_0^2\sim10^{-13}$, far below this threshold.

This negligible correction has two origins. First, the cavity couples \textit{collectively} to $N$ unit cells, whereas ferroelectric order requires a \textit{local} reduction of the polarization stiffness, resulting in a $1/N$ suppression [Eq.~\eqref{cavity_corr}], analogous to collective dilution in polaritonic chemistry~\cite{Du2023}. Second, at room temperature, $k_{\mathrm B}T/h\simeq6$\,THz exceeds the characteristic polariton frequencies of a few THz. Since cavity coupling leaves the leading classical contribution to equilibrium fluctuations unchanged, the remaining quantum corrections are small, yielding $f(T)\ll1$. We therefore conclude that coupling to the resonant LC cavity mode alone cannot account for the observed polar distortions, consistent with the TEM observations on truncated, nonresonant structures.

The negligible contribution from the resonant LC mode, together with the observation of polar distortions in truncated structures, motivates us to consider the electrostatic role of the metallic environment~\cite{Pilar2020,Andolina2025}. Spatial variations of polarization generate bound charges and an associated electrostatic energy cost, which can be reduced by screening charges in a nearby metallic structure. To estimate this effect, we approximate the metal as an ideal conducting plane adjacent to the SrTiO$_3$ film and consider a polar distortion extending laterally over a distance comparable to the metallic gap width, $d$. For $d\gg\ell$, where $\ell$ is the film thickness, metallic screening is particularly effective for in-plane polarization. Indeed, although the screening contributions are comparable for both polarization orientations, the depolarization energy is much larger for the out-of-plane component. The resulting electrostatic energy therefore favors in-plane over out-of-plane polarization, consistent with the TEM observations. For an in-plane polar distortion, screening substantially reduces the depolarization energy, leaving a positive contribution to the stiffness of order
\begin{equation}
\Omega_{\rm dep,m}^2 \sim
\frac{Z^2\ell}{Md\varepsilon_0\varepsilon a^3},
\end{equation}
where $Z$ is the effective polar-mode charge, $a$ the SrTiO$_3$ lattice parameter, and $\varepsilon_0\varepsilon$ the background permittivity. Within a quartic Landau model, neglecting spatial polarization
gradients, an equilibrium displacement $Q\simeq17\,\mathrm{pm}$ measured by TEM within the metallic gap requires
$-\Omega_{\rm int}^2=\Omega_{\rm dep,m}^2+uQ^2/M$, where $\Omega_{\rm int}^2<0$ represents an effective intrinsic
stiffness that incorporates effects of strain, defects, and fluctuations. For $d=1\,\upmu\mathrm{m}$, using the expression derived in the supplementary materials~\cite{Suppl-Info}, we estimate
$\Omega_{\rm dep,m}/(2\pi)\simeq4\,\mathrm{THz}$ and $\sqrt{-\Omega_{\rm int}^2}/(2\pi)\simeq5\,\mathrm{THz}$.
The latter lies below the unscreened depolarization frequency $\Omega_{\rm dep,0}/(2\pi)\simeq6.7\,\mathrm{THz}$~\cite{Suppl-Info}, showing that, within this simplified model, metallic screening can stabilize a finite in-plane polarization that would otherwise be suppressed by depolarization effects.

The importance of electrostatic boundary conditions has also been demonstrated in ferroelectric BaTiO$_3$ thin films sandwiched between metallic SrRuO$_3$ electrodes, where incomplete screening destabilizes uniform polarization and favors multidomain configurations~\cite{PhysRevLett.123.147601}. Although a quantitative assessment would require accounting for the actual resonator geometry and potential multidomain configurations, our results identify metallic electrostatic screening as a plausible mechanism for stabilizing local polar order, even in the absence of electromagnetic resonance.

\subsection*{Discussion and Outlook}

Our experiments and theoretical analysis point to distinct roles of the metallic environment and electromagnetic resonance in controlling ferroelectricity. While TEM reveals pronounced in-plane polar distortions even in truncated metallic structures lacking an LC resonance, PFM measurements show persistent electrical switching in resonant and quasi-resonant cavities, and no persistent switched domains in strongly detuned or nonresonant structures. Our theoretical analysis identifies electrostatic screening as a plausible mechanism for stabilizing polar order but does not explain the resonance dependence of electrical switching. Understanding how the cavity resonance enables switching is therefore a central question raised by our findings.

An important aspect of this question concerns the orientation of the polarization. The predominantly in-plane ionic displacements observed by TEM do not necessarily reflect the polarization direction of the electrically switched domains. Indeed, vertical PFM measures surface displacements rather than polarization directly, making it difficult to determine which polarization component is reversed during switching. The extremely small cavity-induced correction to the polarization stiffness suggests that a simple equilibrium renormalization of the ferroelectric free energy is unlikely to account for this difference.

One possibility is that cavity coupling may modify the energy landscape by lowering the energy barrier for electrical switching, as suggested by the reduction in PFM nucleation and bias voltages with decreasing cavity-gap width. Alternatively, cavity coupling may mainly influence the orientation and stability of polar domains, rather than directly inducing polar order. A similar distinction was recently highlighted in quantum Hall systems at millikelvin temperatures, where cavity vacuum fluctuations were shown to favor the collective alignment of pre-existing stripe order~\cite{Graziotto2026}. In contrast, our experiments are performed at room temperature, where equilibrium quantum effects of cavity coupling are expected to be small, as discussed above. However, the DC field applied during PFM writing drives the polarization away from equilibrium, with its subsequent relaxation governed by competing polarization configurations, metastable states, nucleation barriers, and domain-wall dynamics. Despite its negligible effect on the equilibrium polarization stiffness, cavity coupling strongly affects the soft-phonon dynamics through the formation of phonon polaritons. Whether this modification can influence the microscopic pathways of polarization switching and relaxation remains an open question, calling for further polarization-resolved measurements and a microscopic description of the interplay between cavity fields and polar-domain dynamics. More broadly, our findings establish electromagnetic environment engineering as a promising route to stabilize local polar order and control electrical switchability in quantum materials, without relying on large structural distortions induced by strain or defects, or on intense external driving.


\bibliography{main} 
\bibliographystyle{unsrt}


\section*{Acknowledgments}
 M.~M. and P.~N. acknowledge support from and access to the Micro and Nano Characterization Facility (MNCF) and the National Nanofabrication Centre (NNfC) at CeNSE, as well as the Advanced Facility for Microscopy and Microanalysis (AFMM) at the Indian Institute of Science.
\paragraph*{Funding:}
M.~M. acknowledges the start-up grant from the Indian Institute of Science (IISc) under Grant No. IE/CARE-23-0303. M.~M. and S.~D. acknowledge financial support from the Ministry of Education, Government of India, under the STARS-2 scheme (Grant No. MoE-STARS/STARS-2/2023-1055). S.~D. acknowledges support from the Scheme for Transformational and Advanced Research in Sciences (MoE-STARS/STARS-2/2023-0048), the Fund for Improvement of S\&T Infrastructure (FIST) (Grant No. SR/FST/ET-II/2023/1233(C)), and the start-up grant from the Indian Institute of Science. A.~H., M.~T., K.~B., S.~P., and A.~M. acknowledge PhD fellowships from the Indian Institute of Science. D.~H., M.~U., and I.~P. acknowledge support from the French National Research Agency (ANR) under Grant No. ANR-23-CE30-0030 (``SUPER2DTMD'').




\clearpage

\section{Materials and Methods}
\label{methods}

\subsection{SrTiO\texorpdfstring{$_3$}{3} thin film synthesis and processing} Stoichiometric SrRuO$_{3}$ (SRO) and SrTiO$_{3}$ (STO) thin films were synthesized by pulsed laser deposition (PLD) using stoichiometric ceramic targets. The SRO layers were deposited at a substrate temperature of 720$^{\circ}$C using a laser fluence of 1.0 J cm$^{-2}$ and a laser repetition rate of 4 Hz. Under these growth conditions, the SRO deposition rate was calibrated to approximately 1\,nm per 100 laser pulses. STO thin films were deposited at a substrate temperature of 680$^{\circ}$C using a laser fluence of 0.6\,J\,cm$^{-2}$ and a repetition rate of 2\,Hz. The corresponding STO growth rate was calibrated to approximately 1\,nm per 10 laser pulses. The film thicknesses were controlled by adjusting the total number of laser pulses according to the calibrated deposition rates. Here, the SRO layer (10\,nm) was deposited prior to the STO layer (85\,nm), thereby forming the desired bilayer architecture. The resulting heterostructures were subsequently annealed in an oxygen atmosphere. The structural quality and composition of the thin films were characterized by X-ray diffraction (XRD), Raman spectroscopy, and transmission electron microscopy (TEM), as described below.

\subsection{Metamaterial cavity design and simulations}

The unit cells of the THz split-ring resonator metamaterial (MM) cavities were designed and simulated using CST Studio Suite and COMSOL Multiphysics. The 150-nm-thick aluminum (Al) layer was modeled as a lossy metal with a conductivity of $3.56\times10^{7}$\,S/m. To determine the uncoupled LC resonance, the MM cavities on the STO/MgO substrate were initially simulated using the background dielectric constant of STO, $\epsilon_{\infty}=5.2$, without including the dispersive phonon contribution. The LC resonance frequency was tuned across the STO soft phonon frequency of 2.5\,THz by varying the dimensions of the MM unit cell. Eigenmode analyses were employed to determine the resonance frequencies and electromagnetic mode profiles, while frequency-domain simulations were used to evaluate the transmission spectra. The simulated transmission spectra showing the evolution of the uncoupled LC resonance with cavity dimensions are presented in SI. The geometrical parameters corresponding to quasi-resonant cavities ($f_{\rm LC}\simeq1.25$, 1.4, and 1.5\,THz) are $L_x=L_y=23\,\upmu$m, $w=3\,\upmu$m, and $d=1$, 3, and 6\,$\upmu$m, respectively. For resonant cavities ($f_{\rm LC}\simeq2.5$ and 2.8\,THz), we used $L_x=L_y=13\,\upmu$m, $w=3\,\upmu$m, and $d=1$ and 6\,$\upmu$m, respectively. For off-resonant cavities, we used $L_x=L_y=5\,\upmu$m, $w=1\,\upmu$m, and $d=1\,\upmu$m ($f_{\rm LC}\simeq7.6$\,THz), and $L_x=L_y=50\,\upmu$m, $w=5\,\upmu$m, and $d=6\,\upmu$m ($f_{\rm LC}\simeq0.5$\,THz). The geometrical parameters and corresponding LC resonance frequencies are summarized below.\\

\begin{table}[h]
\centering
\caption{Summary of simulated cavity parameters and resonant properties.}
\label{tab:cavity}
\setlength{\tabcolsep}{5pt}
\begin{tabular}{cccccc}
\toprule
Cavity type
& Gap ($\upmu$m)
& \makecell{Resonance frequency\\$f_{\rm LC}$ (THz)}
& \makecell{Mode volume\\(m$^3$)}
& \makecell{$E_{\mathrm{vac}}$\\(V/m)}
& $Q$-factor \\
\midrule

\multirow{2}{*}{Resonant}
& 1 & 2.5 & $2\times10^{-18}$ & 510 & 10 \\
& 6 & 2.8 & $5.8\times10^{-17}$ & 94 & 8 \\
\midrule

\multirow{3}{*}{Quasi-resonant}
& 1 & 1.25 & $4.8\times10^{-18}$ & 480 & 5.5 \\
& 3 & 1.4 & $5.8\times10^{-17}$ & 358 & 4.3 \\
& 6 & 1.5 & $1.5\times10^{-16}$ & 64 & 3.5 \\
\bottomrule
\end{tabular}
\end{table}

To investigate phonon--cavity coupling, the experimentally determined dispersive dielectric function of STO was incorporated into the electromagnetic simulations. The dielectric function was modeled using a Lorentz oscillator with a transverse optical (TO) soft phonon frequency of $\Omega_0/(2\pi)=2.5$\,THz, a damping rate of $\gamma/(2\pi)=2$\,THz, a high-frequency dielectric constant of $\epsilon_{\infty}=5.2$, and a static dielectric constant of $\epsilon_{\rm static}=300$. These parameters were extracted from THz transmission spectroscopy measurements. The resulting transmission spectra and polariton dispersion were analyzed using the microscopic model. Fitting the polariton dispersion (Fig.~\ref{fig:ConcptFig}B) yields a filling factor $f=0.024$ and a normalized coupling strength $\eta=\Omega_R/f_{\rm LC}\simeq 0.6$ at resonance, where $\Omega_R$ is half the Rabi splitting, i.e., $2\pi \Omega_R=(\omega_+-\omega_-)/2$, with $\omega_{\pm}$, and the resonance condition $\Omega_0=\omega_{\rm c}\equiv2\pi f_{\rm LC}=2\pi\times2.5\,\mathrm{THz}$.

\subsection{Metamaterial fabrication}

The metamaterial patterns were fabricated on the STO thin films using electron-beam lithography (EBL) and optical lithography. EBL was performed using a Raith Pioneer electron-beam lithography system to define the capacitive gaps with high dimensional precision, achieving a resolution of approximately 500 nm. Optical lithography was performed using a Heidelberg DWL 66+ direct-write laser lithography system to pattern larger-area structures, with a minimum feature size of approximately $2\,\upmu$m. Following lithographic patterning and development, a 150-nm-thick Al layer was deposited by electron-beam evaporation using a Leybold system. A subsequent lift-off process yielded the patterned metamaterial cavities on the STO thin films.  

\subsection{Terahertz Characterization of STO films and metamaterial}
\label{THz_TDS}

Temperature-dependent terahertz time-domain spectroscopy (THz-TDS) measurements were performed to characterize the frequency-dependent dielectric response of the STO thin film grown on an MgO substrate. THz pulses were generated by optical rectification in a ZnTe crystal and detected by electro-optic sampling using a second ZnTe crystal and a balanced photodetector connected to a lock-in amplifier. The transmitted THz electric fields were recorded for the STO/MgO sample and a suitable MgO substrate reference under identical measurement conditions. The corresponding time-domain waveforms were Fourier transformed to obtain the complex transmission spectra, providing both amplitude and phase information over the measured frequency range. 
Low-temperature THz-TDS measurements were performed using a cryogenic setup, providing a reliable spectral range of 0.3--2.4 THz, whereas room-temperature measurements (294 K) covered a frequency range of 0.3--3.0 THz. The complex transmission spectra were subsequently used to extract the frequency-dependent complex dielectric function $\tilde{\epsilon}(\omega)$ and optical conductivity $\tilde{\sigma}(\omega)$ of the STO thin film using the thin film approximation formula,
\begin{equation}
\tilde{\epsilon}(\omega) = 1 +
\frac{\textrm{i} c (1+n_{\mathrm{MgO}})}
{\omega \ell}
\left[
\frac{1}{\widetilde{T}(\omega)}-1
\right]
\label{eq:THz-cond-Extrc}
\end{equation} 
\begin{equation}
\tilde{\sigma}(\omega) = -\textrm{i}\omega \varepsilon_0 [ \tilde{\epsilon}(\omega)-1]
\label{eq:THz-conductivity}
\end{equation}
where \(c\) is the speed of light, \(n_{\mathrm{MgO}}=2.283\) is the refractive index of the MgO substrate, \(\ell\) is the STO film thickness, and \(\widetilde{T}(\omega)\) is the complex transmission coefficient of the STO/MgO sample normalized with respect to the substrate MgO.

To experimentally validate the ultrastrong light--matter coupling, we performed THz time-domain transmission spectroscopy on MM cavities fabricated on an 85-nm-thick STO film grown on an MgO substrate. The transmission spectra of quasi-resonant ($f_{\rm LC}\sim1.4$\,THz) and near-resonant ($f_{\rm LC}\sim2.3$\,THz) cavities are presented in Fig.~\ref{fig:ConcptFig}B, together with the STO phonon response. The near-resonant cavity was intentionally designed with a slight detuning from the STO phonon resonance to resolve the lower-polariton (LP) mode within the experimental bandwidth (0.3--3.0\,THz) and frequency resolution. The measured LP resonances are in good agreement with the simulations. The weaker LP signal for $f_{\rm LC}\sim1.4$\,THz is attributed to the smaller number of resonators in the MM array ($\sim40\times40$) compared with the array for $f_{\rm LC}\sim2.3$\,THz ($\sim100\times100$), which yields a stronger far-field response. 

\subsection{SrTiO\texorpdfstring{$_3$}{3} thin film characterization} \label{Supl-Charaterization}

\noindent\textbf{\uline{Piezoresponse force microscopy switching spectroscopy (PFM-SS)}}: Measurements were performed in contact mode using a conductive PFM tip as the local electrode to investigate the local electromechanical response of the STO thin film. Local piezoresponse hysteresis and butterfly loops were obtained by sweeping the applied DC voltage between positive and negative bias values. A small a.c. bias (1--5V) was applied simultaneously at the contact resonance frequency ($\sim3$70 kHz). For each hysteresis cycle, the voltage was initially swept from 0 V to a positive maximum, then through zero to a negative maximum, and finally returned to 0 V. The resulting PFM amplitude and phase responses were recorded as a function of the applied voltage.\\
Spatially resolved piezoresponse force microscopy (PFM) measurements  was performed on a 2-D grid of spatially distributed points, yielding an array of local piezoresponse hysteresis loops. At each point, a triangular d.c. bias $V_{dc}$ was applied to the conductive probe, which concentrates the electric field in a volume of $\sim $10–50 nm and induces local domain nucleation and growth. A small a.c. bias (1 V) was applied simultaneously at the contact resonance frequency ($\sim3$70 kHz). The electromechanical response was read as the phase $\theta(V_{dc})$ and amplitude values of the first harmonic ($\sim$370 kHz). The phase was offset-corrected so that the two polarization states sit at $\theta\simeq 0^0$ and $\theta\simeq 180^0$.

For each loop, the positive and negative nucleation biases, $V_{{\rm c}+}$ and $V_{{\rm c}-}$, were taken as the d.c. bias at which the phase first departs from its constant pre-switching value by a set-point of 3$\%$. Specifically, on the up-sweep branch:
\begin{equation}
    V_{{\rm c}+} = \text{min} ~ \left\{ V_{\rm DC}: \frac{|\theta (V_{\rm DC}) - \theta^{-}_{0}|}{\theta_{max} - \theta_{min}} \geq 0.03 \right\}
\end{equation}
and on the down-sweep branch:
\begin{equation}
    V_{{\rm c}-} = \text{max} ~ \left\{ V_{\rm DC}: \frac{|\theta (V_{\rm DC}) - \theta^{+}_{0}|}{\theta_{max} - \theta_{min}} \geq 0.03 \right\}
\end{equation}

Here, $\theta^{\pm}_{0}$ denotes the initial phase plateau (mean of the first points of the corresponding branch), and $\theta_{\max}-\theta_{\min}$ is the loop phase span. For loops exhibiting a phase span of approximately $180^{\circ}$, this criterion corresponds to a phase change of $5.4^{\circ}$ from the initial plateau. The onset of nucleation was operationally defined as the first bias at which this condition was met. The subsequent reversal of the PFM phase reflects the growth of the nucleated domain and is associated with the coercive bias~\cite{Nucl-bias-1}, rather than the onset of nucleation. The loop shift (imprint) and the nucleation half-width were then calculated at each pixel as
\begin{equation}
    V_{\mathrm i} = \frac{V_{{\rm c}+}+V_{{\rm c}-}}{2},
    \qquad
    V_{\mathrm c} = \frac{V_{{\rm c}+}-V_{{\rm c}-}}{2}.
    \label{eqn:Vc}
\end{equation}
The resulting quantities were plotted as two-dimensional maps over the scanned grid. 

\noindent\underline{\textbf{Temperature-dependent PFM measurements}}: For temperature-dependent PFM measurements, the sample stage was heated above room temperature in a controlled manner and subsequently allowed to cool and thermally stabilize for 15--20\,min before measurements were performed, to minimize thermal drift and tip-induced thermal and electrostatic effects. The amplitude ($A$) and phase responses were analyzed to evaluate the temperature dependence of the local polar response. PFM loops were acquired at multiple locations at each temperature and averaged to obtain a representative loop. The amplitude variation, $\Delta A=A_{\rm max}-A_{\rm min}$, was extracted from each individual loop and averaged over all measurements at a given temperature. The resulting mean amplitude variation was normalized to its maximum value at 294\,K to quantify its temperature dependence (Fig.~\ref{fig:PFM-TD}E). The uncertainty was estimated using the standard error of the mean, calculated as the standard deviation of $\Delta A$ divided by the square root of the number of measurements. The results are presented as normalized mean values $\pm$ standard error of the mean, with the latter normalized by the same reference value.

\noindent \underline{\textbf{Scanning Kelvin Probe Force Microscopy (SKPFM)}}:
Scanning Kelvin probe force microscopy (SKPFM) measurements\cite{SKPFM-2} were performed using an Asylum Research MFP-3D Origin+ atomic force microscope to spatially map the local surface contact potential difference ($V_{\textrm{CPD}}$) distribution of the SrTiO$_{3}$ films and its evolution across the cavity and non-cavity regions. Measurements were performed in amplitude-modulated Kelvin probe force microscopy (AM-KPFM) mode using a conductive atomic force microscopy (AFM) probe. The measurements were acquired in lift mode at lift heights of 30, 50, and 100 nm to evaluate the spatial dependence of the measured surface potential and to minimize contributions from short-range topographic interactions.

Surface potential was measured in two-pass lift mode. In the first pass, the topography was recorded. In the second pass, the tip followed the same line at a fixed lift height (typically 10--100\,nm) with the mechanical excitation switched off. A bias $V = V_{\textrm{DC}}+V_{\textrm{AC}} \sin(\omega t)$ was applied between the tip and sample, with an initial DC bias of 3\,V and an AC amplitude of 1\,V at a modulation frequency of 75\,kHz.
\begin{equation}
F_{\omega} \propto \frac{dC}{dZ} (V_{\textrm{DC}}-V_{\textrm{CPD}}) V_{\textrm{AC}}.
\end{equation}
The electrostatic interaction between the probe and the sample was detected through the cantilever response, and a feedback loop adjusted $V_{\textrm{DC}}$ to null the cantilever oscillation at the modulation frequency $\omega (F_{\omega} = 0$), at which point $V_{\textrm{DC}} = V_{\textrm{CPD}}$. The nulling voltage was recorded at every pixel to give the contact potential difference (CPD) map. The CPD is related to the difference between the sample and tip work functions by $V_{\textrm{CPD}}=(\phi_{\textrm{sample}}-\phi_{\textrm{tip}})/e$, with the sign convention determined by the electrode to which the bias is applied (the tip in this experiment). The resulting compensation voltage was used as a measure of the local CPD, thereby providing a spatially resolved map of the surface potential. Surface-potential maps were acquired over regions containing the split-ring resonator gaps as well as adjacent areas outside the cavity. Particular attention was paid to the potential contrast across the cavity gaps and its spatial correlation with the regions exhibiting polarization switching in PFM. Measurements at multiple lift heights were used to assess the reproducibility and spatial dependence of the observed potential contrast and to minimize possible contributions from topographic cross-talk. 

The cavity regions exhibit a clear surface-potential contrast relative to the bare STO film. This contrast may reflect local changes in the electrostatic potential associated with polar distortions within the metallic gaps. In particular, the bound charges associated with a finite in-plane polarization and their screening by the metallic electrodes may contribute to the measured surface-potential distribution. The spatial correlation between the surface-potential contrast and the cavity geometry is consistent with the presence of local polar order within the metallic gaps. Since the contrast follows the cavity footprint rather than topography, electrode edges, or thickness steps, it suggests the electrostatic signature of the cavity-induced ferroelectric order and not an imaging artifact.

\noindent\underline{\textbf{Local DC switching and box-in-box poling measurements}}: A box-in-box (BiB) poling protocol was employed to spatially resolve the electrically induced contrast. A predefined DC voltage was applied using the conductive PFM tip over an outer square region, followed by a voltage of opposite polarity over a smaller inner square. After removal of the DC bias, the entire region was imaged by PFM to visualize the resulting amplitude and phase contrast between the oppositely poled regions and the surrounding unpoled film. The corresponding AFM topography is provided for each BiB switching measurement to verify that the observed PFM contrast is not associated with poling-induced topographic changes. To assess the stability and retention of the switched domains, the same regions were imaged at different times after removal of the applied DC bias for resonant and quasi-resonant cavities, off-resonant cavities, metallic electrode gaps, and bare STO.

\noindent\underline{\textbf{Transmission Electron Microscopy (TEM) Characterization}}: High-resolution cross-sectional transmission electron microscopy (HR-TEM) was employed to investigate the local crystal structure and atomic-scale structural distortions of the STO thin film. Cross-sectional specimens of bare STO and STO containing the capacitive gap, both on MgO substrates, were prepared by focused ion beam (FIB) milling using a Helios 5 UX dual-beam system to enable examination of the gap region and the adjacent STO region outside the gap along the film thickness. Cross-sectional specimens were imaged in High-Angle Annular Dark-Field Scanning Transmission Electron Microscopy (HAADF-STEM) using a Thermo Fisher Scientific TITAN Themis 300 TEM equipped with a Cs aberration corrector and a SuperX G2 quad EDS detector, operated at an accelerating voltage of 300 kV. The probe convergence angle was set to 24.5 mrad, with a HAADF detector collection angle of 48-196 mrad. Images were acquired along the appropriate crystallographic zone axis to resolve the atomic columns of the STO lattice. The atomic column positions were extracted from the HAADF-STEM images using the Atomap library, which enables automated atomic-position identification and analysis. The experimentally determined atomic positions were subsequently compared with a reference lattice constructed from the surrounding undistorted STO region. The local crystal symmetry and atomic displacements were analyzed from the atomic-resolution images to identify structural modifications associated with the metal gap-induced polar state. The images also provided information on the thickness, growth quality and interface structure of the STO film on the MgO substrate.

For each Ti atomic column, the displacement from its corresponding position in the reference lattice was determined as a two-dimensional displacement vector, $u_i=(u_{x,i},u_{z,i})$, where $u_{x,i}$ and $u_{z,i}$ are the in-plane and out-of-plane displacement components, respectively. The displacement magnitude and orientation were calculated as
\begin{equation}
    |u_i|=\sqrt{u_{x,i}^2+u_{z,i}^2},
    \qquad
    \theta_i=\operatorname{atan2}(u_{z,i},u_{x,i}),
\end{equation}
where $\operatorname{atan2}(y,x)$ is the two-argument arctangent function that returns the angle of the vector $(x,y)$ with respect to the positive $x$-axis, accounting for the signs of both components. The displacement vectors were represented in polar plots to visualize their magnitude and orientation (Fig.~\ref{fig:TEMFig}C), with $0^{\circ}$ and $180^{\circ}$ corresponding to displacements along $+x$ and $-x$, respectively. They were also overlaid on the HAADF-STEM images, with arrows pointing from the reference lattice positions toward the measured atomic positions and lengths proportional to the displacement magnitudes. The histograms in Fig.~\ref{fig:TEMFig}D of the main text were constructed from the displacement magnitudes $| u_i|=\sqrt{u_{x,i}^2+u_{z,i}^2}$ of all analyzed Ti atomic columns, irrespective of their displacement orientations. While the histograms characterize the magnitude distribution, the polar plots retain information on both the magnitude and orientation of the displacements.

\noindent\underline{\textbf{X-Ray Diffraction (XRD) measurements}}: The structural properties and crystallinity of the STO/SRO heterostructures grown on (001)-oriented MgO substrates were characterized using a Bruker D8 X-ray diffractometer equipped with Cu K$\alpha$ radiation ($\lambda = 1.5405\,\mathring{\text{A}}$). Symmetric $\theta-2\theta$ scans were performed around the pseudocubic (002) reflection to evaluate the out-of-plane crystallographic structure of the heterostructures. The presence of well-defined film-related diffraction features was used to assess the crystalline quality of the heterostructures. 

\noindent\underline{\textbf{Raman Measurements}}: Temperature-dependent Stokes Raman spectra were recorded using a Renishaw inVia Qontor spectrometer equipped with a Montana cryostat over a spectral range of 60--500 cm$^{-1}$. Excitation was provided by a 532\,nm laser at 10.8\,mW, with an 1800\,lines/mm grating achieving a spectral resolution of 0.93\,cm$^{-1}$. A Leica 50LWD ($50\times$) objective with a numerical aperture of 0.5 was used for excitation and collection. The measured beam profile yielded a full width at half maximum (FWHM) of approximately 2.32\,$\upmu$m, enabling spatially resolved Raman measurements within the 3- and 6-$\upmu$m cavity gaps and in the surrounding bare SrTiO$_3$ regions.

\noindent\underline{\textbf{Raman susceptibility calculation}}: According to the fluctuation-dissipation theorem, the Stokes Raman intensity is related to the imaginary part
of the Raman susceptibility, $\chi''_{e}$, through
\begin{equation}
I \propto \chi''_{e} (1+n_B),
\end{equation}
where $$n_B = \frac{1}{\exp \left(\frac{\hbar \omega}{k_{\textrm{B}} T}\right)-1}$$ is the Bose thermal occupation factor at the Raman shift frequency $\omega$. The Raman susceptibility is obtained by correcting the measured Stokes intensity for the Bose occupation factor, allowing direct comparison of the vibrational response at different temperatures.\\

\end{document}